\documentclass[11pt,a4paper]{article}
\usepackage{jheppub}

\notoc

\title{
Are neutrinos their own antiparticles? \\
The quest for neutrinoless double beta decay
}

\author{Frank F. Deppisch}
\affiliation{University College London, Gower Street, London WC1E 6BT, United Kingdom}
\emailAdd{f.deppisch@ucl.ac.uk}

\abstract{
The Standard Model is astonishingly successful, yet incomplete. It cannot explain neutrino masses or the universe's matter-antimatter asymmetry. The search for neutrinoless double beta decay is our most promising path to unlock these mysteries. In probing the fundamental nature of the neutrino, it will decide on the fate of the Standard Model.
}

\begin{document}

\maketitle
\flushbottom
\section*{Ghosts leading the way}
In the Standard Model of particle physics, fundamental matter particles, like electrons and quarks, are described as Dirac fermions. They are distinct from their antimatter counterparts, distinguishable by their electric charge. The prediction that such antimatter must exist was the most profound consequence of Paul A. M. Dirac’s formulation of his eponymous equation. It may therefore be surprising that there is an alternative formulation not requiring the existence of antimatter, proposed in 1937 by Ettore Majorana \cite{Majorana:1937vz}. He demonstrated theoretically that fermions could be their own antiparticles as long as they are electrically neutral. While not applicable to charged matter fermions such as electrons and quarks, neutrinos (the little neutral ones) could be Majorana fermions.

This would not be the first sign that neutrinos are an anomaly within the Standard Model: they are electrically neutral; they only interact very weakly with the other particles; they have such tiny masses (at least $10^6$ times lighter than the next-lightest matter particle, the electron), that they were introduced in the Standard Model as massless. The discovery of neutrino oscillations (another unique property) proved this wrong: neutrinos do have a tiny, but non-zero, mass. How neutrinos get such small masses is tightly connected to the question whether neutrinos are Dirac or Majorana fermions. If they are Dirac, they can acquire their mass through the celebrated Higgs mechanism, as do the charged fermions. This requires only a minor modification of the Standard Model. If neutrinos are Majorana, their mass must be generated through a new, yet unknown, mechanism. This will point towards fundamentally novel physics beyond the Standard Model.

The distinction whether a particle is identical to its antiparticle may seem arbitrary and rather academic. From a theoretical perspective, the distinction is fundamental as it decides on the underlying symmetry that nature is built on. Symmetries, and their corresponding conservation laws, have proven a foundational concept in theoretical particle physics. In the context of Majorana versus Dirac neutrinos, the real question is whether lepton number is conserved or not. Lepton number ($L$) is defined as $L = +1$ for electrons, muons, tauons (the charged leptons) and the corresponding neutrinos ($\nu_e$, $\nu_\mu$, $\nu_\tau$), and $L = -1$ for their anti-particles: positrons, anti-muons, anti-tauons and the anti-neutrinos ($\bar\nu_e$, $\bar\nu_\tau$, $\bar\nu_\tau$). So far, all processes that we observed conserve lepton number. If neutrinos are Majorana fermions, we have, e.g., $\nu_e = \bar\nu_e$ and lepton number is not conserved. We therefore look for “lepton number violating” processes. Neutrinoless double beta ($0\nu\beta\beta$) decay, as discussed below, is the most promising case for discovery. 

A possible consequence of lepton number violation is glaringly obvious: the universe is made almost entirely out of particles instead of antiparticles. This is surprising because in the Standard Model, particles and antiparticles are either created or annihilated in pairs. The famous example is electron-positron annihilation into energy (photons) or their creation from energy. Such processes leave the universe in a symmetric state, leading to the prediction that virtually all matter should annihilate to energy. Instead, the violation of lepton number, heralded by Majorana neutrinos, opens a pathway to explain the so-called matter-antimatter asymmetry of the cosmos. Determining whether neutrinos are Dirac or Majorana is thus one of the most pressing questions in modern theoretical physics. Searching for neutrinoless double beta decay is the most compelling way to answer it.

\section*{Neutrinoless double beta decay}
\begin{figure}
    \centering
    \includegraphics[width=0.75\linewidth]{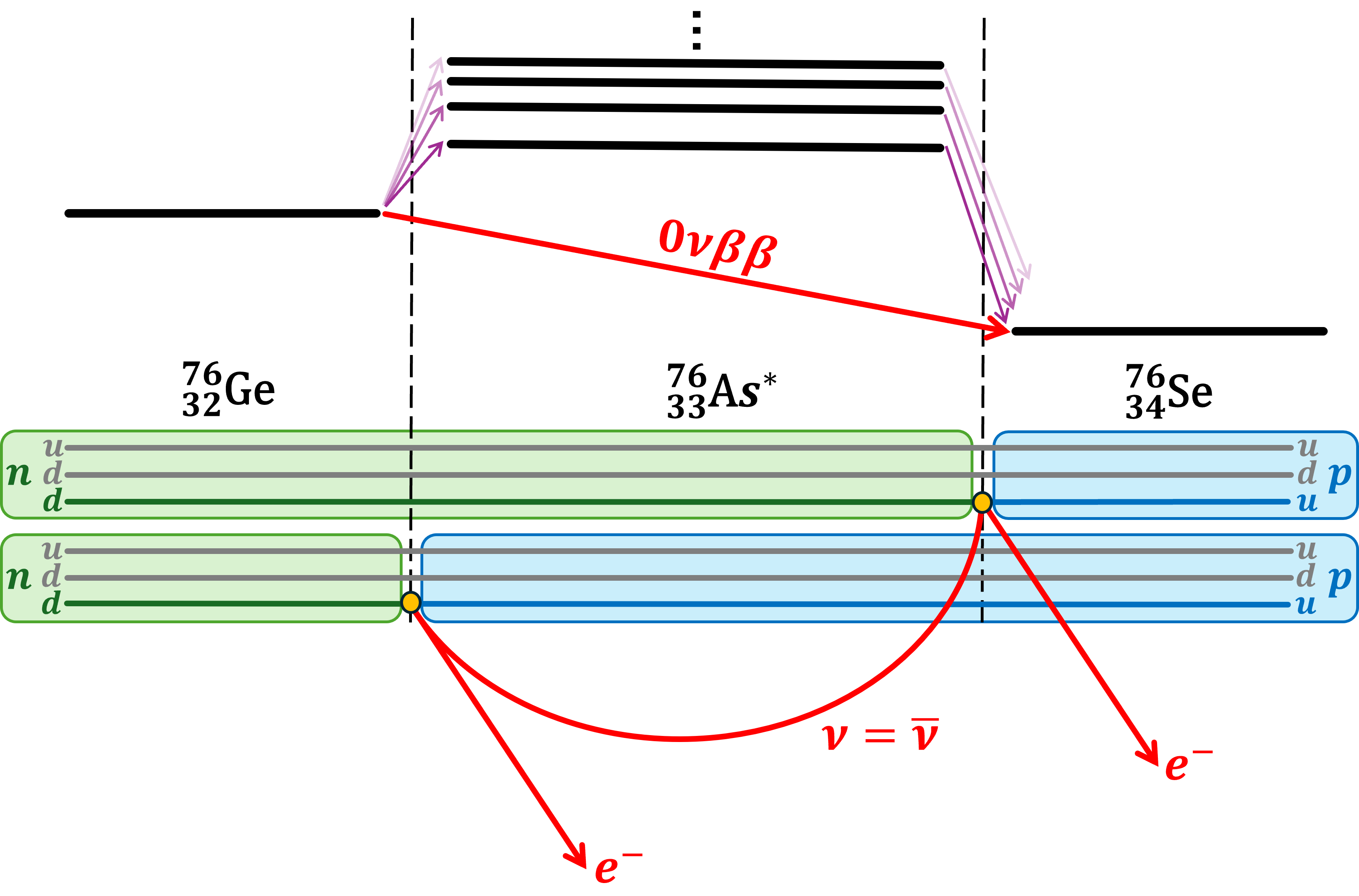}
    \caption{Neutrinoless double beta ($0\nu\beta\beta$) decay of Germanium-76 as example. As the nucleus undergoes the decay, it first changes into an excited state of Arsenic-76 (following the first beta transition) and finally to the ground state of Selenium-76. The diagram is only possible if the neutrino $\nu$, exchanged between the interactions, is its own anti-particle. The two electrons ($e^-$) escape the atom and are detected.}
\label{fig:diagram}
\end{figure}
Soon after Ettore Majorana’s proposal of a different type of fermion, Wendell H. Furry proposed neutrinoless double beta decay as a way of testing it \cite{Furry:1939qr}: two neutrons ($n$) simultaneously transform into two protons ($p$), emitting two electrons. The process is visually represented in Fig.~\ref{fig:diagram}. At the fundamental level of the Standard Model, it corresponds to two weak interactions each changing a down-quark to an up-quark and involving an electron and an anti-neutrino. Crucially, the neutrino is exchanged as a virtual particle between the two interactions, but this is only possible if it is a Majorana fermion ($\nu=\bar\nu$). In the Dirac neutrino case, neutrinoless double beta decay is not possible. As the process takes place inside an atomic nucleus, it gives rise to a radioactive nuclear decay. In Fig.~\ref{fig:diagram}, it is shown for the element Germanium-76, where $A=76$ is the mass number of the isotope: ${}_{32}^{76}\text{Ge} \to {}_{34}^{76}\text{Se} + e^- e^-$. Lepton number is not conserved but changes by two units. In extensions of the Standard Model, with new exotic particles and interactions, diagrams other than Fig.~\ref{fig:diagram} may exist. As such, neutrinoless double beta decay is a universal test of lepton number conservation \cite{Deppisch:2012nb}.

Not all atomic elements can undergo neutrinoless double beta decay, even for Majorana neutrinos. It can only occur if the decaying isotope is heavier than the decay product. Also, it must be lighter than the intermediate isotope (Arsenic-76) or the resulting single beta decay will occur much faster. There are only a handful of isotopes that are experimentally relevant which, for example, are sufficiently abundant in nature. As a side note, calling the decay “neutrinoless” may seem odd, given its importance to understand neutrinos. The term only refers to the fact that no neutrinos are emitted in the process. 

\begin{figure}
    \centering
    \includegraphics[width=0.75\linewidth]{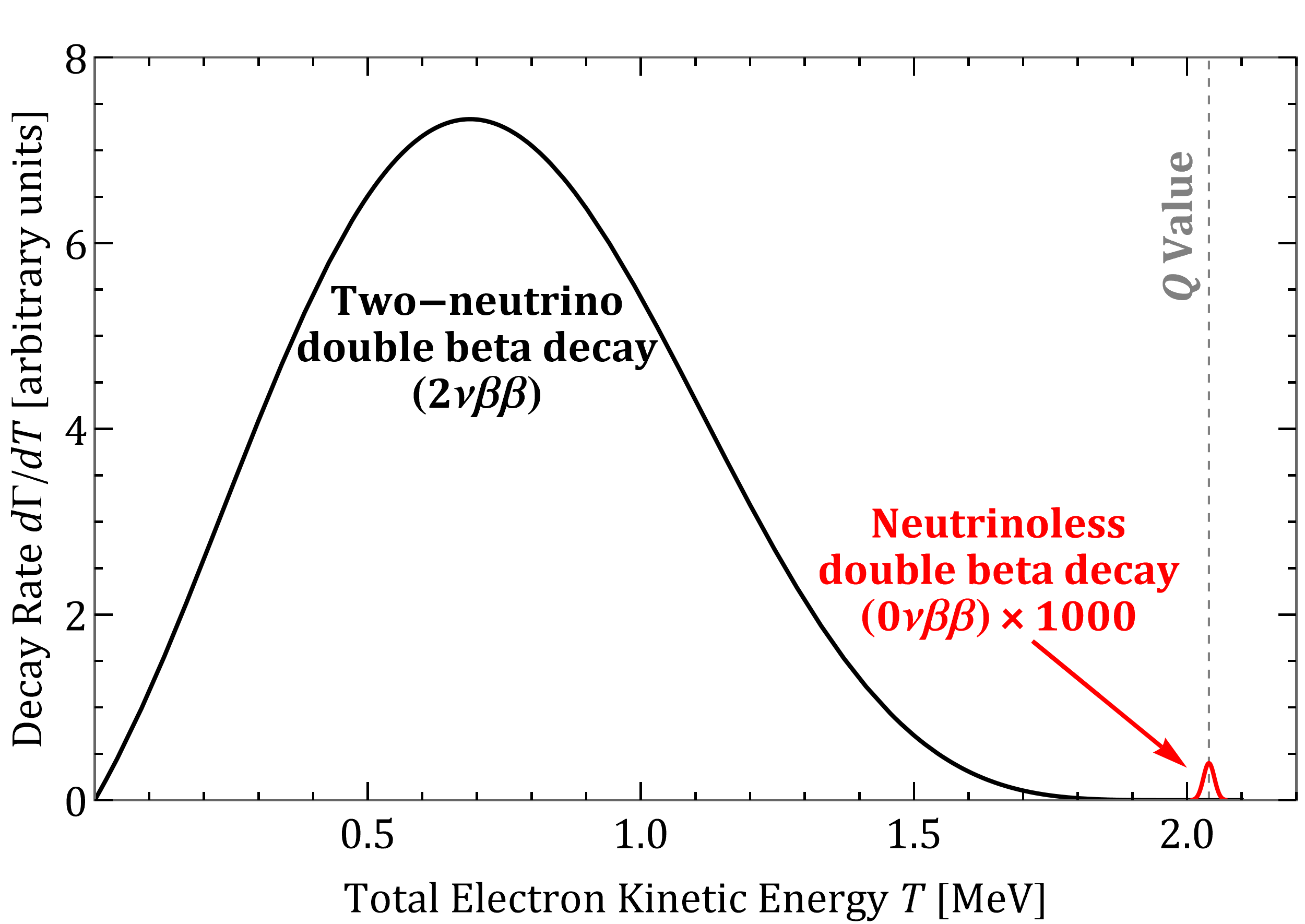}
    \caption{Decay rate spectrum of two-neutrino ($2\nu\beta\beta$) and neutrinoless ($0\nu\beta\beta$) double beta decay with respect to the total kinetic energy of the emitted electrons. The $0\nu\beta\beta$ rate assumes a half-life of $10^26$~years, but it has been multiplied by a factor of $1000$ to be visible in the figure.}
\label{fig:spectrum}
\end{figure}
This differs from a related process: two-neutrino double beta ($2\nu\beta\beta$) decay \cite{Goeppert-Mayer:1935uil}. Compared to Fig.~\ref{fig:diagram}, it corresponds to “cutting” the neutrino loop and allowing the two anti-neutrinos to escape: ${}_{32}^{76}\text{Ge} \to {}_{34}^{76}\text{Se} + e^- e^- + \bar\nu\bar\nu$. This process has already been observed in several isotopes, with extremely long half-lives, for example in Germanium-76 with $T_{1/2}^{2\nu} \approx 2\times 10^{21}$~years. It is, in fact, the rarest type of process ever seen in nature so far. Unfortunately, we cannot conclude that neutrinos are Majorana fermions from its observation. This is because the emitted anti-neutrinos are practically undetectable due to their weak interactions with matter. It is therefore not possible to definitively determine if a two-neutrino double beta decay conserves lepton number or not. This begs the question how to distinguish it from neutrinoless double beta decay. The answer is that experiments measure the sum of the kinetic energies of the emitted electrons. In neutrinoless double beta decay, this total kinetic energy has a always  fixed value ($Q = 2.04$~MeV  for Germanium-76), determined by the mass difference between the initial and final nuclei, see Fig.~\ref{fig:spectrum}. In two-neutrino double beta decay, the energy is shared between the electrons and anti-neutrinos, resulting in a continuous spectrum for the total electron kinetic energy. This is the main way to experimentally distinguish the processes but note that Fig.~\ref{fig:spectrum} is highly simplified. It neglects other background processes that experiments fight against and the neutrinoless double beta signal has been artificially enhanced to make it visible; it really is a tiny bump besides the two-neutrino double beta mountain.

\section*{A theoretical and experimental challenge}
While the importance of neutrinoless double beta decay and the consequences of its observation are undisputed, theoretical physicists face a challenge in describing the process precisely. The half-life of neutrinoless double beta decay is inversely proportional to the square of the so-called effective Majorana neutrino mass $m_{\beta\beta}$: $(T_{1/2}^{0\nu})^{-1} = G^{0\nu} |\mathcal{M}^{0\nu}|^2 |m_{\beta\beta}|^2$. It is also given in terms of the phase space factor $G^{0\nu}$ and the nuclear matrix element $\mathcal{M}^{0\nu}$, which are properties of the decaying isotope. $m_{\beta\beta}$ depends on the neutrino masses and quantifies their “Majorana-ness”, approaching zero if neutrinos are Dirac. The goal is to measure $|m_{\beta\beta}| > 0$ to determine that neutrinos are Majorana. As the decay has not been observed yet, we can only set an upper limit until now. The most sensitive search so far has been conducted by the KamLAND-Zen experiment using the isotope Xenon-136. It concluded that the half-life is longer than $T_{1/2}^{0\nu} > 3.8\times 10^{26}$~years \cite{KamLAND-Zen:2024eml}. This translates to an upper limit on $|m_{\beta\beta}| < 28-122$~meV, where the range indicates the current theoretical uncertainty. This reflects the difficulty to precisely calculate the so-called nuclear matrix element $\mathcal{M}^{0\nu}$. It requires solving an incredibly complex many-body quantum mechanical problem. Refining these theoretical calculations is a major, ongoing effort in the nuclear theory community, but one with a clear path on how to approach it \cite{Belley:2023lec}.

Neutrinoless double beta decay is, at best, extremely rare. With half-lives longer than $10^{26}$~years \cite{KamLAND-Zen:2024eml, LEGEND:2025jwu}, one would need to wait $10^{16}$ times the current age of the universe for any given nucleus to decay in this way. This makes the extensive past and ongoing effort to search for neutrinoless double beta decay an unprecedented success in experimental physics. To further push the envelope, collaborations around the world are deploying ton-scale amounts of isotope, with ultra-sensitive detectors, in pristine environments, deep underground. These efforts will probe neutrinoless double beta decay half-lives as long as $10^{28}$~years \cite{Agostini:2022zub}. This will push the sensitivity towards the effective Majorana neutrino mass as low as $|m_{\beta\beta}| \approx 10$~meV. This mass regime is highly relevant as it overlaps with expectations from neutrino oscillations. It also allows a comparison with cosmological observations of the impact of neutrino masses on structure formation in the universe \cite{Elbers:2025vlz}. 

\section*{Conclusion}
The observation of neutrinoless double beta decay would be a watershed moment in physics. It will prove the Majorana nature of neutrinos. It will point towards novel physics beyond the Standard Model and it will require our understanding of a new mechanism of mass generation. It will also confirm that lepton number is not a conserved symmetry and provide a pathway to understanding the matter-antimatter asymmetry of the universe~\cite{Deppisch:2015yqa}. As experimentalists continue to push the envelope of detecting this ultra-rare process, theoretical physicists must persistently refine their calculations. This vital synergy ensures that if a signal is finally observed, we will possess the tools to fully comprehend its profound implications.


\begin{acknowledgments}
Prepared as invited contribution to \href{https://epn.eps.org/epn-57-4/}{Europhysics News, Issue 57-4} (\href{https://doi.org/10.1051/epn/2026411}{doi.org/10.1051/epn/2026411}). F.~F.~D. acknowledges support from the UK Science and Technology Facilities Council (STFC) via the Consolidated Grants ST/X000613 and UKRI4244.
\end{acknowledgments}


\bibliographystyle{JHEP}
\bibliography{references}
\end{document}